\documentclass[conference]{IEEEtran}
\IEEEoverridecommandlockouts
\usepackage{cite}
\usepackage{amsmath,amssymb,amsfonts}
\usepackage{algorithmic}
\usepackage{makecell, multirow, booktabs, threeparttable}
\usepackage{graphicx}
\usepackage{textcomp}
\usepackage{xcolor}
\usepackage{soul}
\def\BibTeX{{\rm B\kern-.05em{\sc i\kern-.025em b}\kern-.08em
    T\kern-.1667em\lower.7ex\hbox{E}\kern-.125emX}}
\begin{document}

\title{Is High-Bandwidth Flash Cost-Effective? A Cross-Layer Analysis of When and Where\\It Pays Off in LLM Serving\vspace{-0.15cm}}

\author{
\IEEEauthorblockN{Taixin Li\textsuperscript{1*},\,Yuhan Que\textsuperscript{1*},\,Tianyu Liao\textsuperscript{1,2},\,Zekai Chen\textsuperscript{1},\,Xiangqi Dong\textsuperscript{1},\,Yu Wang\textsuperscript{1},\,Huazhong Yang\textsuperscript{1},\,Xueqing Li\textsuperscript{1}}
\textsuperscript{*}Equal Contributions; \textsuperscript{1}Electronic Engineering, BNRist/SKLSNC, Tsinghua University, China;\\\textsuperscript{2}Tsinghua Shenzhen International Graduate School, Tsinghua University, China
\vspace{-0.5cm}}
\maketitle

\expandafter\def\expandafter\normalsize\expandafter{%
    \normalsize%
    \setlength\abovedisplayskip{0pt}%
    \setlength\belowdisplayskip{8pt}%
    \setlength\abovedisplayshortskip{-8pt}%
    \setlength\belowdisplayshortskip{2pt}%
}

\begin{abstract}
As model sizes and context lengths grow, high-bandwidth flash (HBF) offers a promising solution to the capacity demands of large language model (LLM) serving. Compared with HBM, HBF offers comparable bandwidth at a lower cost per bit. However, the extent to which these storage cost advantages translate into inference cost savings remains unclear. Evaluating the economic benefits of HBF necessitates a cross-layer analysis of its impact on serving. Existing studies give limited attention to cost-effectiveness, either adopt coarse HBF abstractions or time-consuming event-driven models, and focus on isolated architectures or scenarios. This compromises fair comparisons, limits accurate and efficient modeling to support cost analysis, and leaves the multi-level design space underexplored.

To address this gap, this work proposes HBFCostSim, a cross-layer framework for cost analysis in HBF-augmented LLM serving. The proposed cost model quantifies capital expenditure per token, accounting for SLO-constrained throughput, acquisition cost, lifetime, and residual value. HBFCostSim integrates native vLLM scheduling, diverse architectures and data placements, and an efficient behavioral HBF model capturing internal flash mechanisms. With the modeling of scheduling-execution feedback and detailed flash behaviors, the framework achieves average errors of 2.01\% against GPU measurements and 5.10\% against an in-house event-driven HBF model. Multi-level exploration of HBF organization, architecture designs, and system provisioning provides design insights from an economic perspective.
\end{abstract}


\vspace{-0.4cm}
\section{Introduction~\label{intro_sec}}
\begin{figure}[t]
    \centering
    \setlength{\abovecaptionskip}{-0.05cm}
    \includegraphics[width=\linewidth]{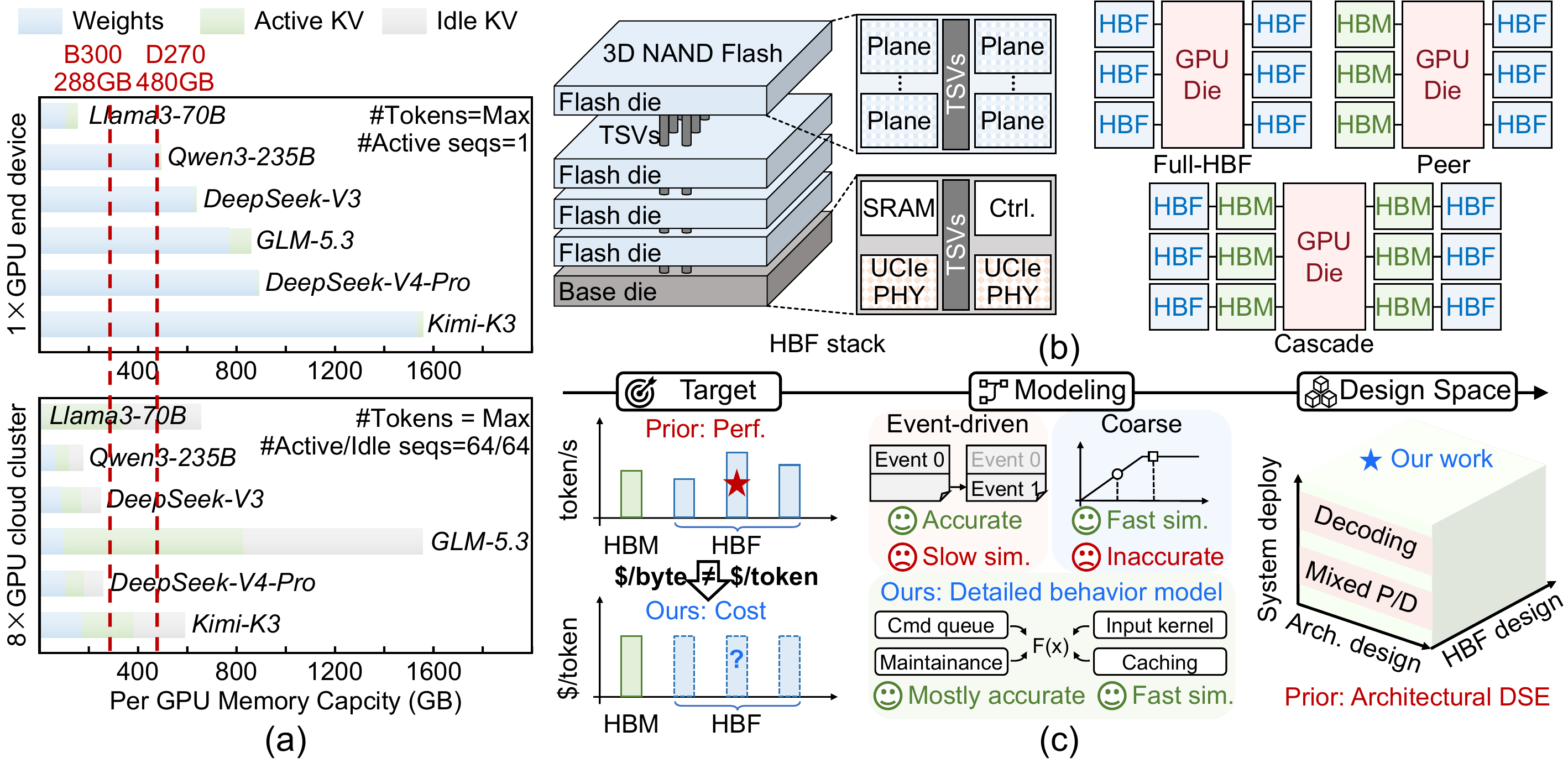}
    \caption{HBFCostSim: (a) Memory capacity bottleneck. (b) HBF and HBF-augmented architectures. (c) Challenges in existing works and motivations.}
    \vspace{-0.5cm}
    \label{intro}
\end{figure}

The continued scaling of large language models (LLMs) toward trillions of parameters and context windows of millions of tokens has turned memory capacity into a critical bottleneck in modern LLM serving~\cite{ma2026challenges}. As shown in Fig.~\ref{intro}(a), model weights can readily exceed the memory capacity of even the most advanced GPUs on end devices. Even in cloud clusters, numerous concurrent sessions, plus idle sessions whose states are retained for agentic workloads, can drive key-value (KV) cache requirements beyond available GPU memories.

High-bandwidth flash (HBF) shown in Fig.~\ref{intro}(b) has therefore emerged as a promising solution to this capacity gap~\cite{ha2026h}. Using advanced packaging similar to those of HBM, an HBF stack offers 8–16$\times$ capacity at a lower cost per bit while maintaining HBM-like bandwidth. The release of the OCP HBF specifications~\cite{ballapuram2026hbf} provides a foundation for HBF development, while a surge of studies has explored HBF characterizations and diverse HBF-augmented architectures~\cite{wang2026flashaccel, oliveira2026flint, zhong2026hbflex, kim2026beyond, anirudh2026splash, hsu2026haven, hu2026hbfsim, li2026hbfsim, petruccihigh, li2026hbf, son2026exploring, yu2026characterizing, wu2026memexplorer, an2026high}.

However, much like the transition from HDDs to SSDs, \textbf{the economic benefits of HBF must be assessed beyond storage costs}, as cheaper capacity alone does not guarantee the cost-per-token benefits in LLM inference, especially given its substantial differences from DRAM~\cite{zhang2024llmcompass, choukse2025splitwise, gu2025pim}. High-latency accesses can compromise bandwidth utilization, while finite endurance risks premature wear-out, potentially increasing the cost of ownership. Evaluating the open design choices within this performance–cost tradeoff requires cross-layer analysis of the serving system, which presents the following challenges.

(i) For \textbf{design targets}, prior works~\cite{wang2026flashaccel, oliveira2026flint, zhong2026hbflex, kim2026beyond, anirudh2026splash} prioritize performance, with rare compound consideration of economic factors such as costs, lifetime, and residual value, which limits fair comparisons across designs. (ii) In terms of \textbf{modeling}, existing event-driven models~\cite{hu2026hbfsim, li2026hbfsim} incur substantial overhead from tracking flash operations at scale, while coarse models~\cite{petruccihigh, li2026hbf, son2026exploring, yu2026characterizing, wu2026memexplorer, an2026high} omit internal flash states and maintenance behaviors that shape serving performance and cost. (iii) Most studies focus on specific architectures or scenarios~\cite{hu2026hbfsim, li2026hbfsim, petruccihigh, li2026hbf, son2026exploring, yu2026characterizing, wu2026memexplorer}, while the \textbf{design space} spanning HBF organization, architectural designs, and system provisioning remains underexplored.

To cope with these challenges, we propose \textbf{HBFCostSim}, a cross-layer simulation and evaluation framework for cost-effective HBF-augmented LLM serving. The cost model quantifies the capital expenditure per token. Extensive sensitivity analysis accounts for the storage price volatility due to nontechnical factors to derive robust and predictive insights. For convincing evaluation, HBFCostSim integrates native vLLM scheduling with an efficient detailed behavioral HBF model considering caching, resource contention, and maintenance to capture their economic implications. We calibrate the framework against measurements on HBM-based GPUs, and validate the HBF model against event-driven simulations. A bottom-up exploration of the cross-layer design space provides insights for HBF designers, architects, and deployers.

The highlighted contributions are summarized as follows:

\begin{itemize}
    \item We present a quantitative cost model to estimate the capital cost per token, including service level object (SLO)-constrained throughput, acquisition cost, service lifetime, and residual value. \textbf{To the best of our knowledge, this model is the first to introduce service lifetime and residual value into HBF serving cost analysis.}
    
    \item We develop an efficient cross-layer framework integrating vLLM scheduling, diverse architectures and data placements, and a behavioral HBF model capturing internal flash mechanisms. The framework achieves average errors of 2.01\% against GPU measurements and 5.10\% against an in-house event-driven HBF model.

    \item Based on HBFCostSim, we explore device-, architecture-, and system-level decision-making problems: which HBF improvements to prioritize, how to design cost-effective GPUs, and where to deploy HBF for greater economic benefits. Instructive insights are presented in Section~\ref{insights}.
\end{itemize}

\section{Background and Related Works}
This section introduces the HBF basics and HBF-augmented architectures, then reviews the limitations of related works.

\subsection{High-Bandwidth Flash}
As shown in Fig.~\ref{intro}(b), HBF stacks flash dies above a logic base die. According to the OCP HBF specification, an HBF stack integrates up to 16 flash dies and exposes UCIe channels of up to 3.072\,TB/s~\cite{ha2026h}. Sandisk specifies a bandwidth of 1.6\,TB/s and a capacity of 512\,GiB~\cite{sandisk2025hbf}. This positions HBF as a HBM-like memory tier offering more cost-effective capacity.

However, HBF specifications and effective utilization remain open questions. (i) OCP specification permits 8-, 12-, and 16-high stacks, optional SRAM scratchpads, and configurable in-flight command limits. Scratchpad capacity, block size, read-disturb thresholds, and program/erase (P/E) endurance remain product-specific, leaving design flexibility. (ii) HBF retains NAND characteristics. Microsecond reads require substantial concurrency to sustain bandwidth, while slow programs and garbage collection (GC) introduce contention and write amplification (WA)~\cite{yang2014garbage}. Each block's limited P/E endurance and read-disturb tolerance constrain lifetime and necessitate refresh~\cite{cai2015read}. HBF performance and lifetime therefore depend on workloads instead of nominal specifications alone.

\subsection{HBF-Augmented Architectures}
Recent HBF-augmented architectures include full-HBF, peer, and cascade designs~\cite{wang2026flashaccel, oliveira2026flint, zhong2026hbflex}. Dedicating all GPU memory sites to HBF maximizes its capacity, but dynamic, latency-sensitive activation and KV-cache accesses impair performance and lifetime. The peer designs replace some HBM stacks with HBF. A common approach prioritizes weights to HBF and activations and KV caches to HBM at the cost of restricting each data type to its pool's bandwidth. Striping data across both pools exposes the aggregate bandwidth, but latency and capacity asymmetries compromise its utilization. Cascade designs connect HBF to the HBM base die as an offload tier. Despite reported performance gains, additional interposer area, interconnects, and HBF stacks increase the costs.

\subsection{Related Works}
Considerable efforts have explored HBF-augmented architectures. Some studies address HBF pain points to improve its performance and lifetime in certain scenarios~\cite{wang2026flashaccel, oliveira2026flint, zhong2026hbflex, kim2026beyond}, while others co-optimize architectures and applications to exploit HBF for substantial speedups~\cite{anirudh2026splash, hsu2026haven}. However, most works employ independently developed simulation models and primarily emphasize performance, with rare consideration of costs over the system lifetime. Both factors hinder comprehensive and fair comparisons within a unified framework.

For characterization and design space exploration (DSE), \cite{hu2026hbfsim} connects GPU execution trace with an event-driven HBF model, while \cite{li2026hbfsim} develops an event-driven LLM serving simulator. Both offer accurate modeling at substantial simulation cost. Other studies utilize coarse models but overlook internal HBF mechanisms altering serving costs, including Micron's comparison of HBF and LPDDR~\cite{petruccihigh}, \cite{li2026hbf}'s KV-cache offloading analysis, full-stack characterizations for decoding~\cite{son2026exploring} and agentic workloads~\cite{yu2026characterizing}, and heterogeneous memory DSE in MemExplorer~\cite{wu2026memexplorer}. Besides, these studies remain confined to performance examination within selected scenarios. While a recent work~\cite{an2026high} extends to economics, its scope is restricted to acquisition cost. Therefore, to our knowledge, comprehensive cost modeling and multi-level DSE across HBF configurations, architectures, and deployment remain open problems requiring accurate and efficient cross-layer evaluation.

\section{HBFCostSim}
This section presents an overview of the proposed framework, and details the core components for cross-layer analysis.

\subsection{Overview}
\begin{figure}[t]
    \centering
    \setlength{\abovecaptionskip}{-0.05cm}
    \includegraphics[width=\linewidth]{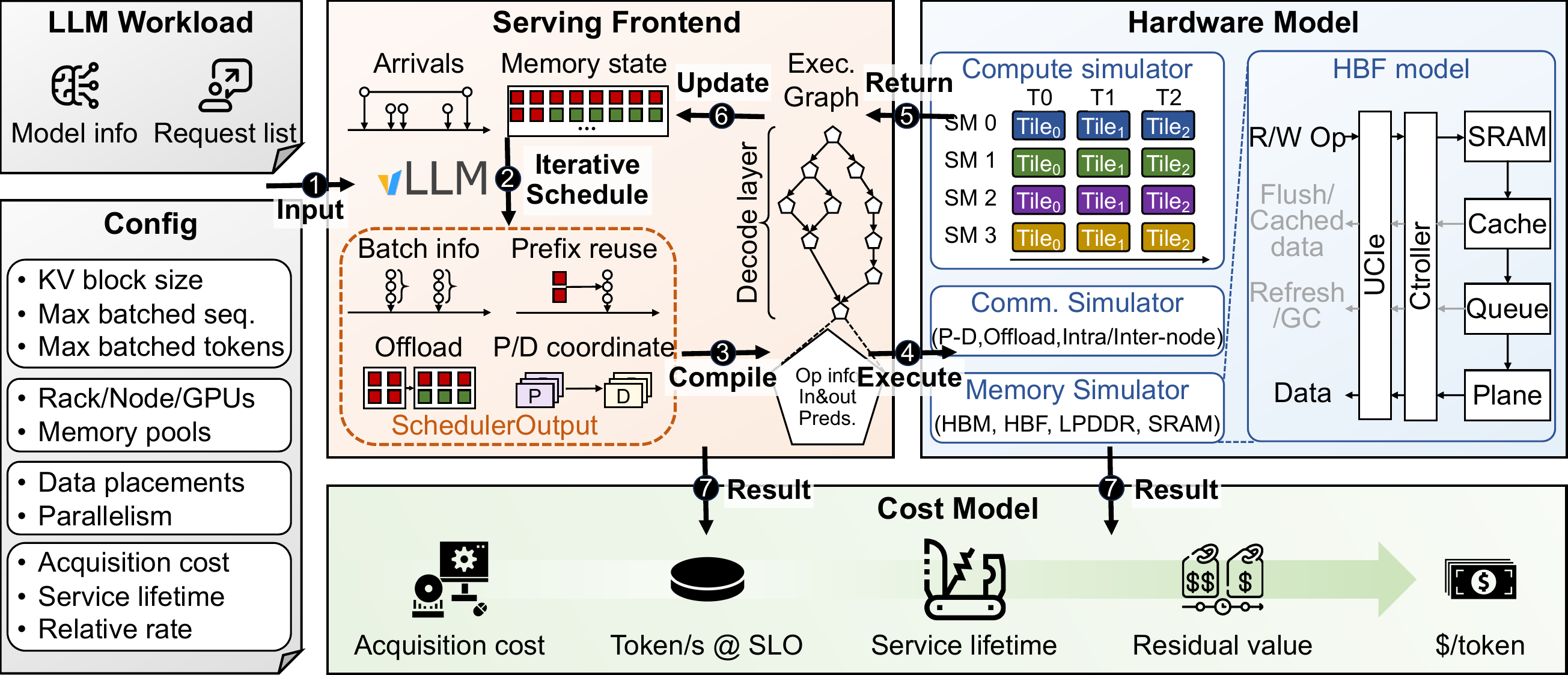}
    \caption{Overview of HBFCostSim with the detailed simulation flow.}
    \vspace{-0.5cm}
    \label{overview}
\end{figure}

Fig.~\ref{overview} illustrates the closed-loop HBFCostSim evaluation flow. Users first configure the workloads and parameters. Given the request trace and current memory state, the native vLLM scheduler (Section~\ref{frontend}) produces a SchedulerOutput at each iteration. HBFCostSim translates this output into a system execution graph of computation, communication, and memory operations with dependencies. The hardware model (Section~\ref{hardware}) dispatches the operations to the corresponding simulators and returns results to updates the simulation clock and memory state in the frontend. This closes the loop where execution influences subsequent batching. Upon completion, the cost model combines serving performance, lifetime estimates, and cost parameters to compute cost per token.

As the design space is huge and complex, we adopt four necessary assumptions to ignore the non-primary factors: (i) Power and associated operating costs are temporarily excluded; (ii) Workload characteristics, throughput and wear rates observed over simulation represent long-term operation. (iii) Data mapping follows a contiguous striped layout within each memory pool to enable parallel access. (iv) Acquisition costs are additive and independent across components. Additional approximations are detailed in subsequent sections.

\subsection{Serving Frontend~\label{frontend}}
Exploring hypothetical HBF-based architectures requires evaluation without numerical inference. However, fixed-trace replay misses feedback between hardware performance, memory availability, and serving decisions. HBFCostSim therefore introduces a high-level abstraction and unified execution graph to preserve native scheduling across configurable architectures.

\textbf{High-level abstraction.} The system is described as racks, nodes, and GPUs, each with communication and memory resources. The GPUs contain memory pools of various media with specified access paths. Data placement and parallelism determine the memory capacity available to the scheduler.

\textbf{Unified execution graph.} Models are decomposed into attention, feed-forward, and residual modules with unified operator descriptions. At runtime, the vLLM scheduler~\cite{kwon2023efficient} coordinates batching, prefix reuse, prefill/decode (P/D) disaggregation, and offloading. The resulting token ranges, cache state, and data transfers instantiate the graph with resource assignments and dependencies for hardware evaluation.

\subsection{Hardware Model~\label{hardware}}
The diverse internal behaviors and configurations of HBF require detailed modeling for reliable cross-layer exploration. However, event-driven simulation incurs excessive state-tracking overhead at each serving iteration. Therefore, HBFCostSim establishes an efficient behaviour model with detailed characterization of internal mechanisms.

\textbf{Execution node:} Compute, memory, and communication service times are aggregated per resource, with overlap allowed across distinct resources. Contention on the shared resources is approximated as mutual exclusion, and competing operations are queued until the resource is released:
\begin{equation}
    t_{\mathrm{node}} = \max_{r\in{R}} t_r + T_{\mathrm{launch}} + \max_{r\in{R}}T_R
\end{equation}

where $R$, $t_r$, and $T_R$ denote the required resources, the resource release time and the resource service duration.

\textbf{HBF:} As shown in Fig.~\ref{overview}, accesses first reach the base-die SRAM via UCIe. Double page buffers in each plane are assumed to handle prefetch~\cite{oliveira2026flint}. The SRAM scratchpad thus caches activations and KV data when space permits. Data are flushed to HBF when the SRAM is full or an idle interval is sufficient for programming. On a cache hit, SRAM returns the data, with service time calculated based on SRAM access and UCIe transfer. The missed access enters the command queues.

Commands execute as a continuous stream. Two approximations are made to simplify its analysis. (i) We examine windows of $W$ commands, with $c_p$ page accesses assigned to Plane $p$. (ii) We use the submission span ($\Delta_p$), measured between the first and last accesses to the same plane, to approximate the streaming overlap from reordering. This is because temporally clustered accesses may delay slot release and limit the admission of subsequent commands. The effective command count is therefore counted as $W+\Delta_p$, and the average per-page service time is estimated as:
\begin{equation}
    \tau = \max_p(\frac{c_p\cdot L}{W+\Delta_p})
\end{equation}

where $L$ denotes access latency. Striped mapping groups contiguous weights and KV caches of requests batched around the same time. This enables direct calculation of $c_p$, refresh triggers, GC reclamation volume, WA, and associated latencies from data size, access granularity, and parallelism. Under the same assumption, maintenance tasks are exclusive against regular accesses but support interruption, with its remaining execution inserted as graph nodes with explicit dependencies. Total HBF service time and lifetime are therefore:
\begin{equation}
    T_{\mathrm{HBF}} = \sum N\cdot\tau + T_{\mathrm{maintenance}}, T_{\mathrm{life}}=t_{\mathrm{sim}}\frac{C\cdot PE}{D_{\mathrm{write}}}
\end{equation}

where $N$ is the number of accessed pages and accounts for partial page utilization under sparse random accesses, $t_{\mathrm{sim}}$ is the simulation time, $C$ is the HBF capacity, and $D_{\mathrm{write}}$ is the write volume in the simulation. Uniform wear is assumed here. 

\textbf{Compute, communication, and DRAM.} As these components are not the primary focus, we use analytical models with effective bandwidth calibrated by kernel type, size, and shape. Tile submission order within kernels is preserved to capture its impact on HBF. Dedicated simulators can also be integrated.

\subsection{Cost Model~\label{cost}}
For an emerging device like HBF, capital expenditure (CAPEX) is critical to assess purchasing decisions. Although CAPEX is an one-time expense, the actual value depends on the tokens served over the system lifetime. This requires a temporal perspective that, to our knowledge, is rarely considered in existing HBF characterizations. Therefore, HBFCostSim proposes a cost model that adopts the common cost-per-token metric~\cite{gu2025pim} and captures acquisition costs, service time, served token amount, device wear-out, and residual values. 
\begin{equation}
    \mathrm{CAPEX} = \frac{\sum C}{\theta\cdot \min T_{\mathrm{life}}+\theta_{\mathrm{res}}\cdot (\max T_{\mathrm{life}}-\min T_{\mathrm{life}})}
    \label{cost_eq}
\end{equation}

In Equation~\ref{cost_eq}, $C$ denotes component acquisition costs, where CPU costs are excluded given our focus on model execution. HBF cost scales with stack height, with an N-high stack priced $\alpha$ times as much as its HBM counterpart. $\theta$ denotes throughput. If HBF wears out first, the remaining lifetime and the residual throughput (($\theta_{\mathrm{res}}$)) capture the residual value of the system, where $\theta_{\mathrm{res}}$ is measured under the same workload using the smallest feasible replica configuration.

\section{Calibration and Validation}
\begin{figure}[t]
    \centering
    \setlength{\abovecaptionskip}{-0.05cm}
    \includegraphics[width=\linewidth]{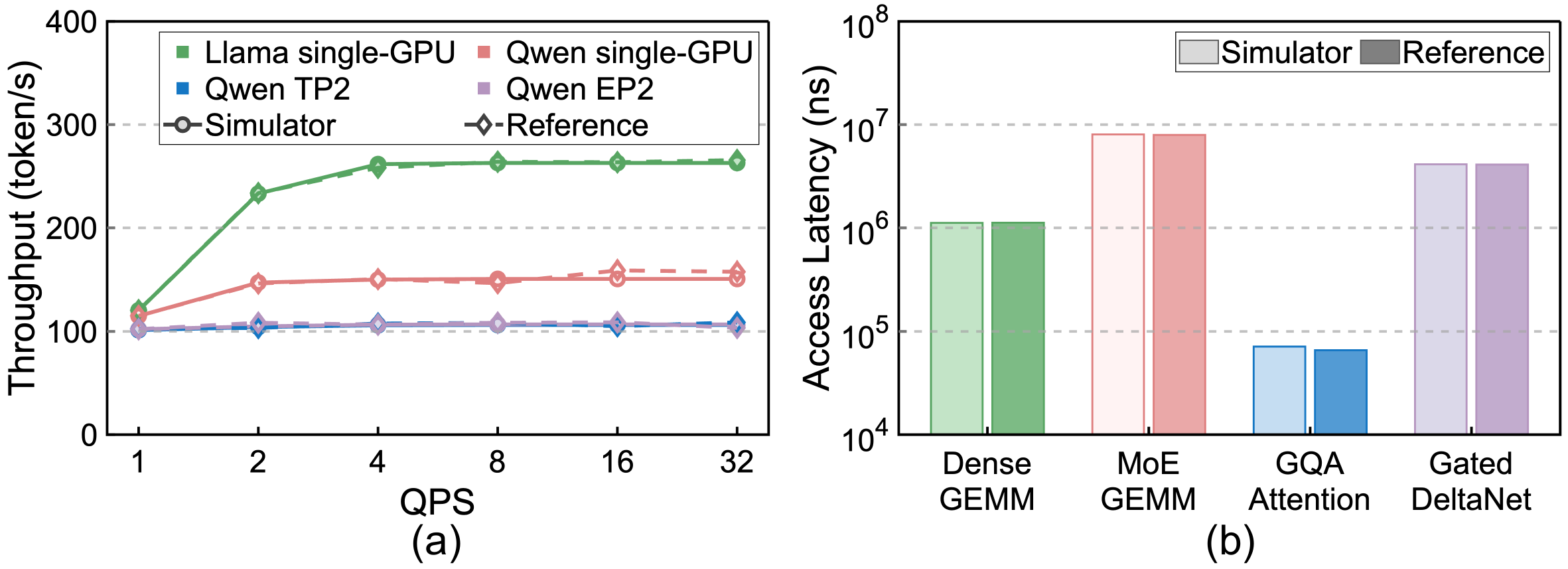}
    \caption{Validation against (a) GPU measurement and (b) event-driven model.}
    \vspace{-0.5cm}
    \label{calibration}
\end{figure}

As HBF products are not available, we calibrate and validate the framework in three parts. \textbf{For non-HBF components}, we measure Llama-3.1-8B and Qwen3.5-35B-A3B on A800 SXM GPUs using vLLM under single-GPU, expert-parallel (EP), and tensor-parallel (TP) configurations. Requests follow Poisson arrivals at different queries per second (QPS), with inputs of lognormal distribution ($\mu$=4096, $\sigma$=0.5) and fixed 128-token outputs, covering diverse sizes. 25\% of the measurements are used for fitting. As shown in Fig.~\ref{calibration}(a), the throughput errors average 2.01\% and peak at 5.13\%. The mean absolute error in P95 time-to-first-token (TTFT) and P95 time-per-output-token (TPOT) is 6.79\% and 4.24\%, respectively. These results support accurate modeling of scheduling-execution dynamics and SLO metrics in HBFCostSim beyond aggregate throughput.

\textbf{For HBF}, our model is validated against an in-house event-driven model based on an HBF prototype. Across four kernels spanning 32 shapes, HBFCostSim achieves an average error of 5.10\% and a maximum of 13.69\% (Fig.~\ref{calibration}(b)). The results suggest modest accuracy loss from the approximations to accelerate simulation while preserving key flash mechanisms.

\textbf{For cost model}, comparable benchmarks are scarce. The cost parameters used in the experiments are adopted from recent public information~\cite{epoch_nvidia_estimates, shi2026aiinfra, siliconsteel_marketdata, memorymarket_lpddr5x}, and we sweep the HBF-to-HBM price ratio ($\alpha$) to account for DRAM price volatility and uncertain HBF pricing. Against~\cite{agrawal2026hbf}, using the same NVL72 configuration, our cost-per-token estimates differ within 10\% under 10\,ms TPOT (\$2.11 versus $\sim$\$2 per 1M tokens).

\textbf{Simulation speed:} Thanks to efficient HBF modeling, HBFCostSim simulates 5.2$\times$10\textsuperscript{9} accesses/s/core on Apple M4 Pro, $\sim$4 orders of magnitude faster compared with the event-driven model in~\cite{li2026hbfsim} (2.7$\times$10\textsuperscript{5} reads/s/core on Apple M5 Pro).

\section{Design Exploration and Discussion~\label{insights}}
\subsection{Experimental Setup}
\begin{table}[t]
    \centering
    \caption{Hardware configurations and parameters}
    \label{setup}
    \renewcommand{\arraystretch}{1.25}
    \resizebox{\columnwidth}{!}{
        \begin{threeparttable}
            \begin{tabular}{c|c}
                \hline
                \textbf{Component} & \textbf{Specifications} \\
                \hline
                B200 GPU & 8 HBM3E, 900\,GB/s NVLink + 50\,GB/s InfiniBand \\
                \hline
                Rubin GPU & 8 HBM4, 1.5\,TB/s NVLink \\
                \hline
                HBM3E & 24\,GB/stack, 1.2\,TB/s/stack \\
                \hline
                HBM4 & 36\,GB/stack, 2.8\,TB/s/stack \\
                \hline
                HBF\tnote{1} & \makecell{
                    1.5\,TB/s UCIe, 16 dies/stack, 32\,GB/die, 48 planes/die, \\
                    4\,KB/page, 1024\,pages/block, 2\,\textmu s read, 75\,\textmu s program, \\
                    3\,ms erase, 10\textsuperscript{5} P/E limit, read disturb 10\textsuperscript{6} senses/block, \\
                    128\,MB SRAM, 1024 in-flight commands} \\
                \hline
                On-chip LPDDR5X\tnote{2} & 480\,GB/GPU, 1.5\,TB/s/GPU \\
                \hline
                Offload LPDDR5X\tnote{3} & 1.5\,TB/2\,GPUs, 1.2\,TB/s/2\,GPUs \\
                \hline
            \end{tabular}
            \begin{tablenotes}[flushleft]
            \footnotesize
            \item[]
            \textsuperscript{1} Based on OCP~\cite{ballapuram2026hbf} and~\cite{oliveira2026flint}.
            \quad
            \textsuperscript{2} Based on Intel D270.
            \quad
            \textsuperscript{3} Based on Vera CPU.
        \end{tablenotes}
        \end{threeparttable}
    }
    \vspace{-0.2cm}
\end{table}

\textbf{Configurations:} We simulate B200 and Rubin to cover different GPU generations, with configurations tailored to each exploration level. For HBF design, we use full-HBF GPUs (8:0) to minimize architecture and system design impacts for evaluating HBF configurations. For architecture design, we compare full-HBF, peer (2:6/4:4/6:2), and cascade (8+8) GPUs. Peer ratios denote HBF:HBM sites, with 2:6 replacing 2 HBM stacks with HBF. 8+8 cascades 8 HBF stacks to 8 HBM. Peer designs further cover 4 placements: HBF-resident weights with HBM-first KV (hier), striped weights with HBM-first KV (w), striped KV with HBF-first weights (kv), and both striped (w+kv), where striping distributes data across the HBM and HBF pools. For deployment, we examine disaggregated P/D~\cite{zhong2024distserve} and compare capacity expansion via HBF, on-chip LPDDR, extra GPUs, and offloading. GPU and HBM costs are amortized over six years~\cite{coreweave2026investor}, and HBF is assumed non-replaceable after wear-out. Table~\ref{setup} summarizes the parameters.

\textbf{Workloads:} We evaluate DeepSeek-V4-Pro and Llama-3.1-405B at their original weight precision with BF16 KV cache to cover diverse model architectures and attention mechanisms. Input/output lengths are fixed at 1K/1K and 32K/1K tokens. The maximum batch size is set to 128, and the requests follow Poisson arrivals with configurable QPS and reuse rates to preserve the dynamic batching and prefix reuse. After initializing the prefix cache via virtual execution without backend simulation, the framework measures P95 TTFT, P95 TPOT, and output-token throughput over a stable serving window.

\subsection{Insights for HBF Designers\label{hbf_des}}
\begin{figure}[t]
    \centering
    \setlength{\abovecaptionskip}{-0.05cm}
    \includegraphics[width=\linewidth]{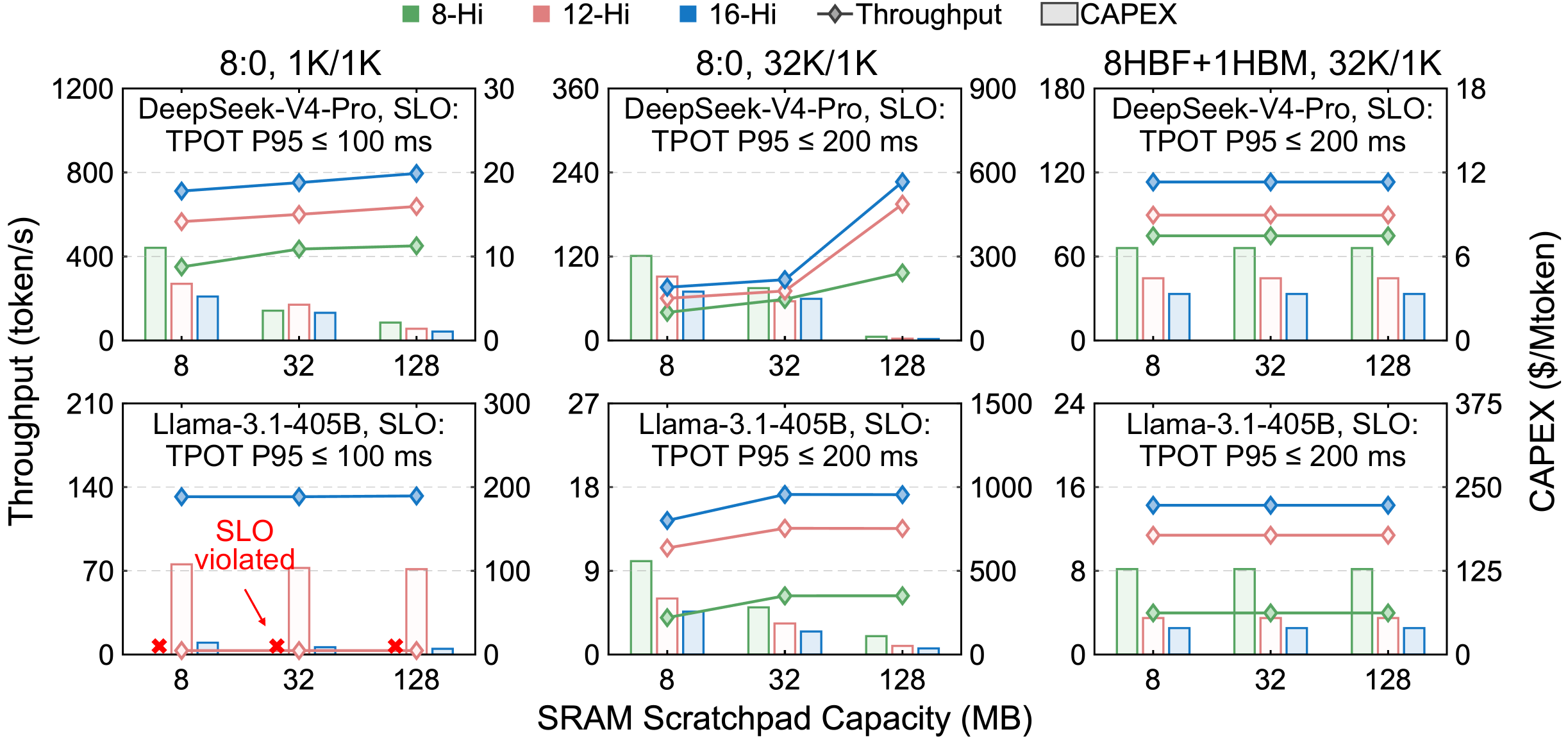}
    \caption{Comparison on HBF resource configurations using B200.}
    \label{hbf_des1}
    \vspace{-0.5cm}
\end{figure}

\textbf{How should resources be allocated in HBF?} Fig.~\ref{hbf_des1} compares stack height and scratchpad capacity under SLO constraints. With sufficient UCIe and inter-die bandwidth, increasing stacked dies from 8-Hi to 16-Hi brings 1.7-2.2$\times$ cost reduction. At fixed base-die area, SRAM expansion from 8 to 128\,MB delivers modest performance gains but reduces costs even more (5.1-22.6$\times$). This is because SRAM absorbs intermediate writes and extends HBF lifetime. A hypothetical 8HBF+1HBM GPU with similar capacity achieves the same effect and reduces scratchpad requirements, which highlights the value of an SRAM or HBM tier for HBF cost-effectiveness.

\begin{figure}[t]
    \centering
    \setlength{\abovecaptionskip}{-0.05cm}
    \includegraphics[width=\linewidth]{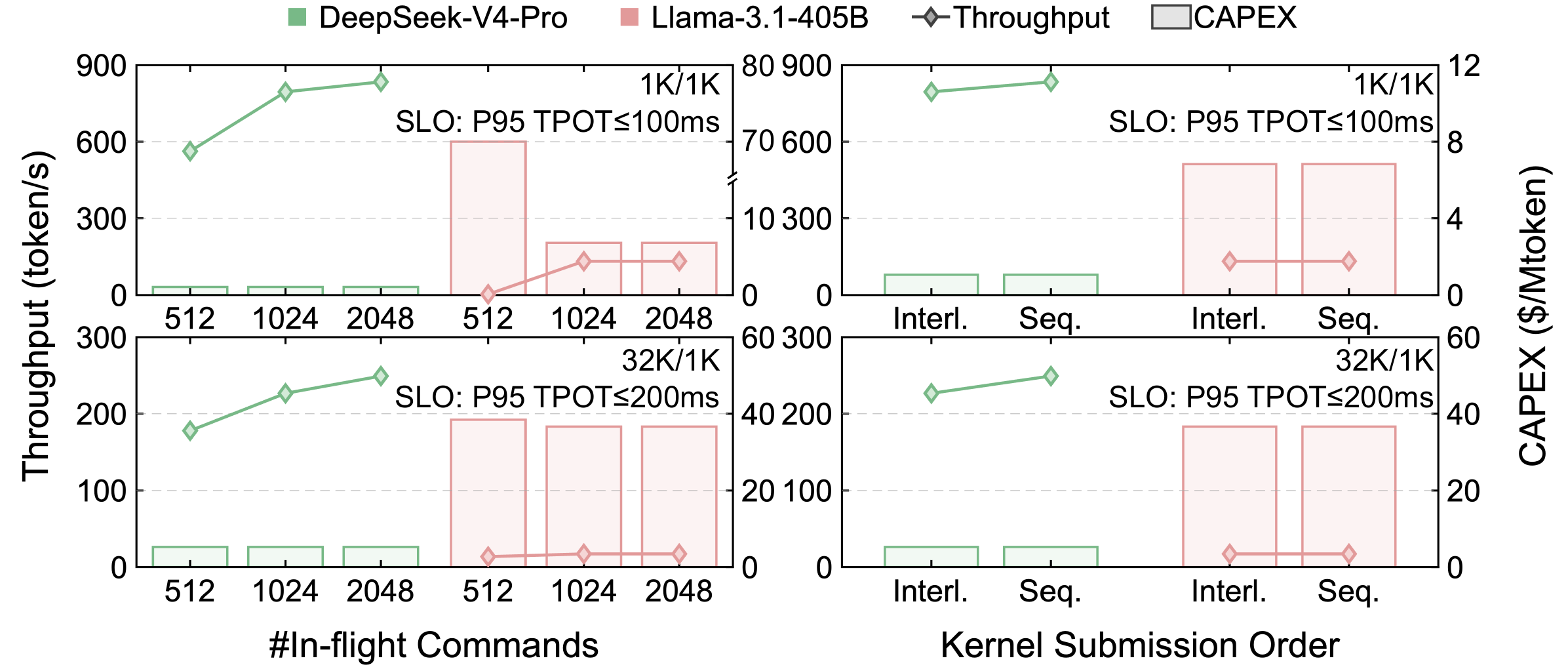}
    \caption{Evaluation of HBF command organizations using B200.}
    \label{hbf_des2}
    \vspace{-0.2cm}
\end{figure}

\textbf{How should commands be organized in HBF?} Fig.~\ref{hbf_des2} examines in-flight command queue and kernel submission order. Increasing queue depth from 1K to 2K enable reordering to improve concurrency across planes, raising throughput by 8\% on average, while depths below HBF parallelism incur $>$2.8$\times$ penalties. Kernels typically interleave tiles across objects to balance GPU streaming multiprocessors (SMs) loads. This is generally expected to increase plane conflicts and degrade performance compared with sequential submission, especially for batched KV accesses and MoE weights. Our counterintuitive finding is that submission order impacts throughput and costs by $<$3\% in both models, which is attributed to the diverse address offsets from dynamic batching and quantization scales in DeepSeek-V4 and, allowing reordering to mitigate conflicts.

\begin{figure}[t]
    \centering
    \setlength{\abovecaptionskip}{-0.05cm}
    \includegraphics[width=\linewidth]{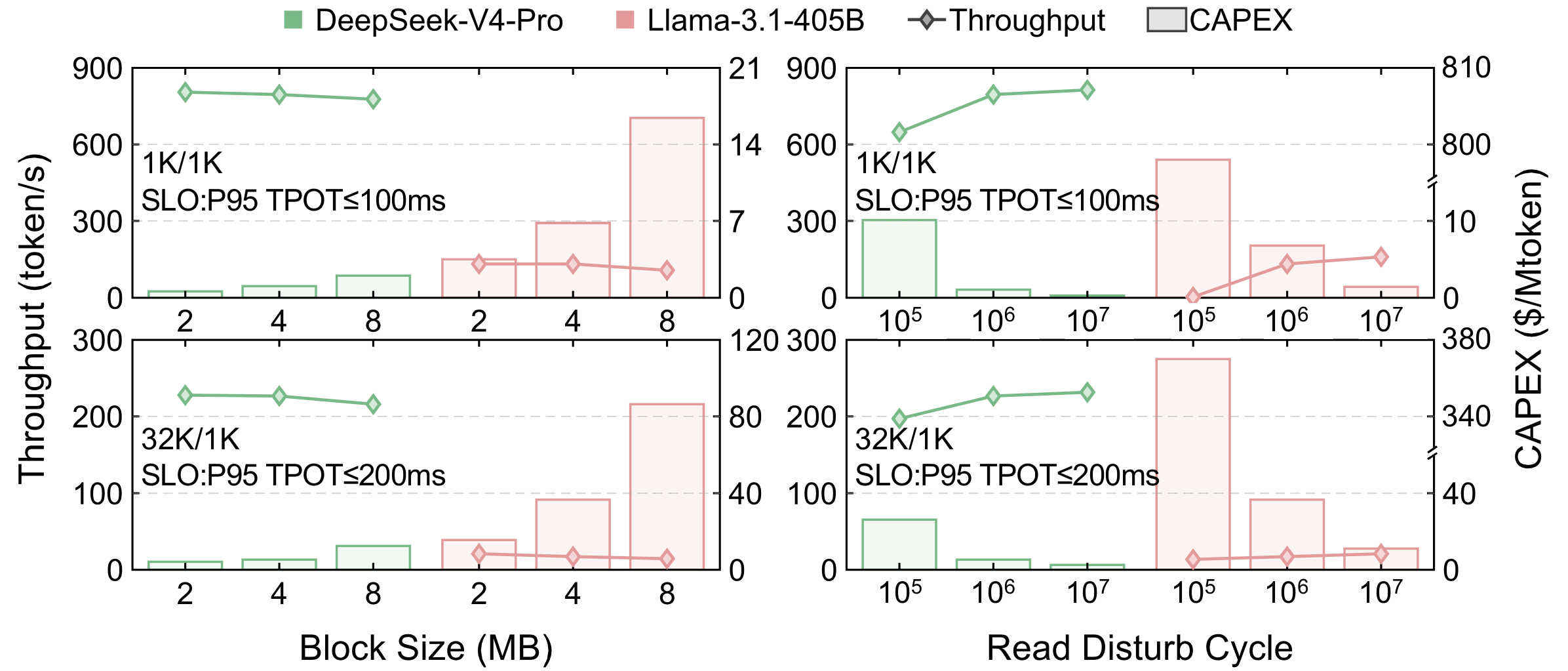}
    \caption{Evaluation of HBF maintenance requirements using B200.}
    \label{hbf_des3}
    \vspace{-0.5cm}
\end{figure}

\textbf{What maintenance requirements must HBF meet?} Fig.~\ref{hbf_des3} evaluates block size and read-disturb thresholds. Since read-disturb counters and GC are block-based, increasing block size from 4 to 8\,MB amplifies refresh and WA, raising cost by 2.25$\times$ on average with negligible impact on throughput. Read disturb shows significant impacts on both aspects. Llama-405B is more sensitive as each iteration reads the entire weights and triggers frequent refresh. Even with DeepSeek-V4, when the threshold falls from 10\textsuperscript{6} to 10\textsuperscript{5}, the throughput decreases by 22.6\% and 14.7\% for short and long sequences, respectively, 

\begin{figure}[t]
    \centering
    \setlength{\abovecaptionskip}{-0.05cm}
    \includegraphics[width=\linewidth]{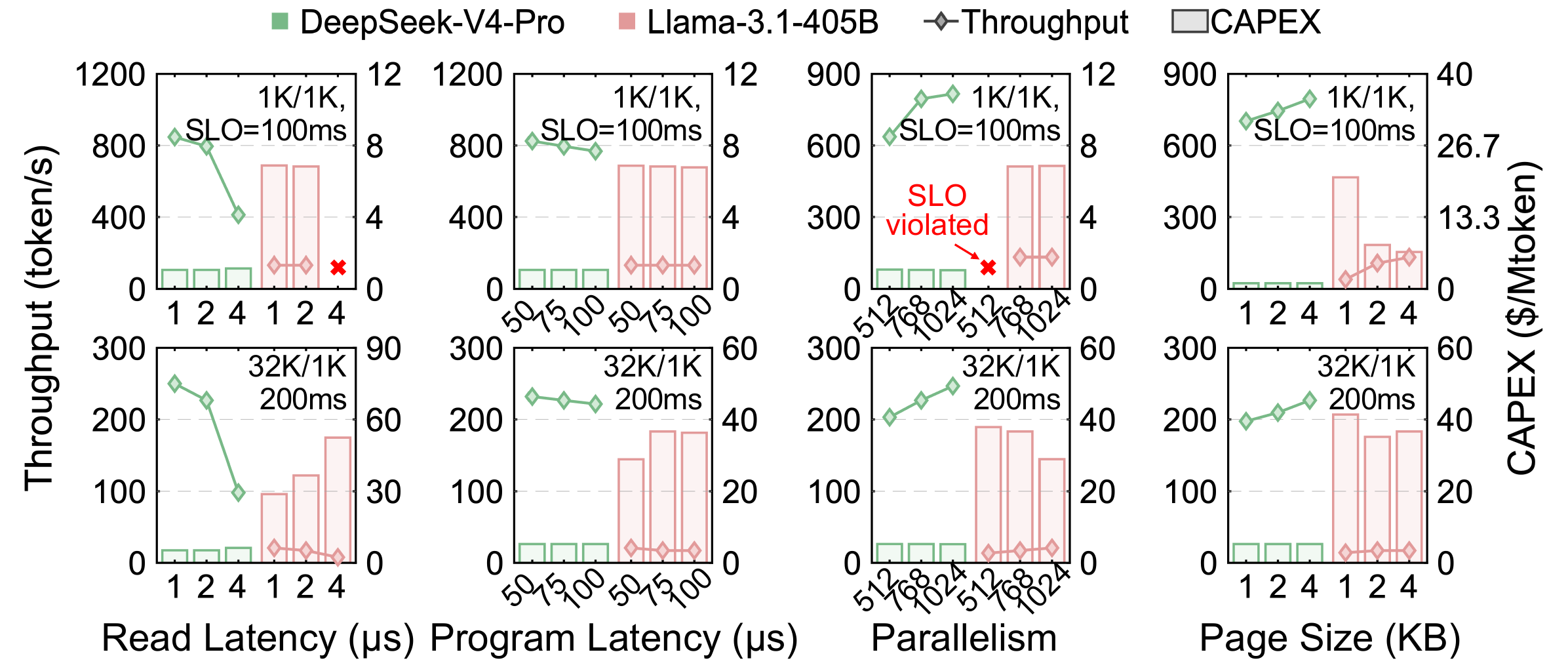}
    \caption{Evaluation of HBF bandwidth improvement ablation using B200.}
    \label{hbf_des4}
    \vspace{-0.3cm}
\end{figure}

\textbf{Which HBF bandwidth improvements should be prioritized?} Fig.~\ref{hbf_des4} varies read/program latency and parallelism at fixed granularity, and page size at fixed bandwidth. Reducing read latency from 4 to 2\,\textmu s delivers more speedups over halving program latency (1.50$\times$ versus 1.07$\times$ on average), as cached writes can be deferred to idle intervals. While faster reads and higher parallelism improve throughput until bound by UCIe bandwidth, their cost benefits are limited by more frequent refresh, resulting in savings of 2.0\%-13.4\% on DeepSeek-V4 and 33.1\%-43.1\% on Llama-405B. Shrinking pages from 4\,KB to 1\,KB offers no throughput gain because transfer overheads outweigh improved intra-plane utilization, which highlights the need for transfer coalescing.

\vspace{-0.2cm}
\subsection{Insights for HBF Architects~\label{hbf_arc}}
\begin{figure}[t]
    \centering
    \setlength{\abovecaptionskip}{-0.15cm}
    \includegraphics[width=\linewidth]{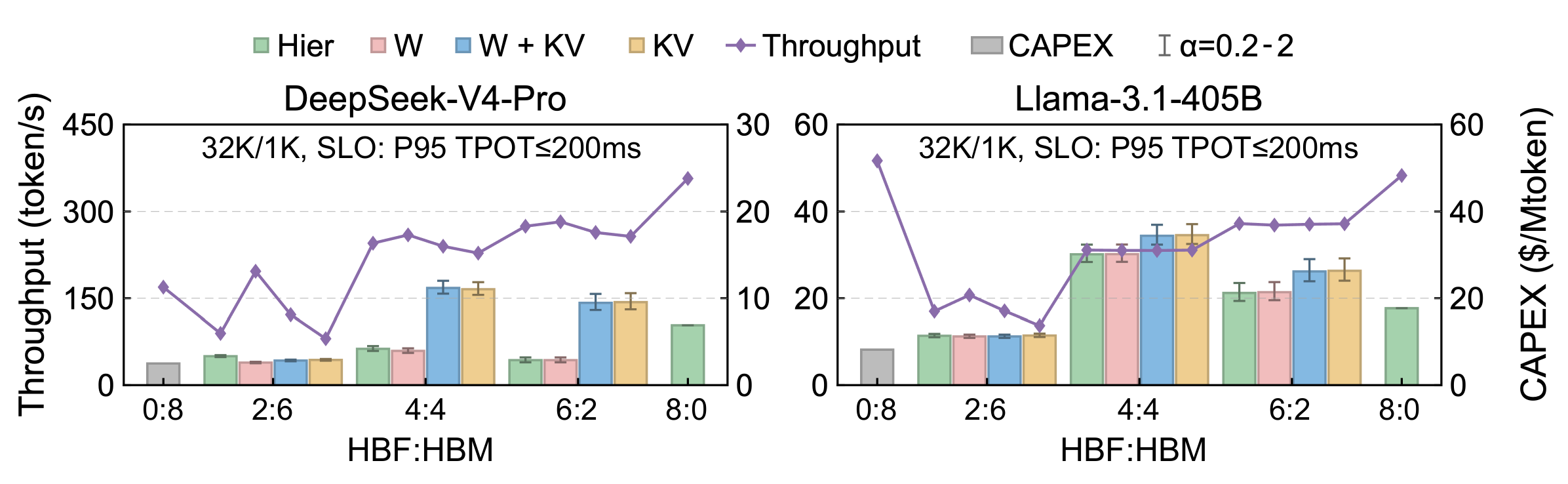}
    \caption{Comparison between placements and HBF:HBM ratios using B200.}
    \label{hbf_arc1}
    \vspace{-0.5cm}
\end{figure}

\textbf{Which data placements and ratios are favaroble?} Fig.~\ref{hbf_arc1} explores data placements and HBF:HBM ratios using EP2 for DeepSeek-V4 and TP2 for Llama-405B to ensure sufficient weight capacity. Minimizing HBF involvement in KV accesses (hier, w) improves throughput and reduces 75.2\% costs on average over kv and w+kv. However, hierarchical placement becomes infeasible with too few HBF stacks. Full-HBF performs the best for DeepSeek-V4 but trails full-HBM for Llama-405B due to heavier KV writes. Among heterogeneous designs, 2:6 offer the minimum cost as it retains substantial performance after HBF wears out. Therefore, data placements and ratios should be co-designed with workloads to save costs.

\begin{figure}[t]
    \centering
    \setlength{\abovecaptionskip}{-0.05cm}
    \includegraphics[width=\linewidth]{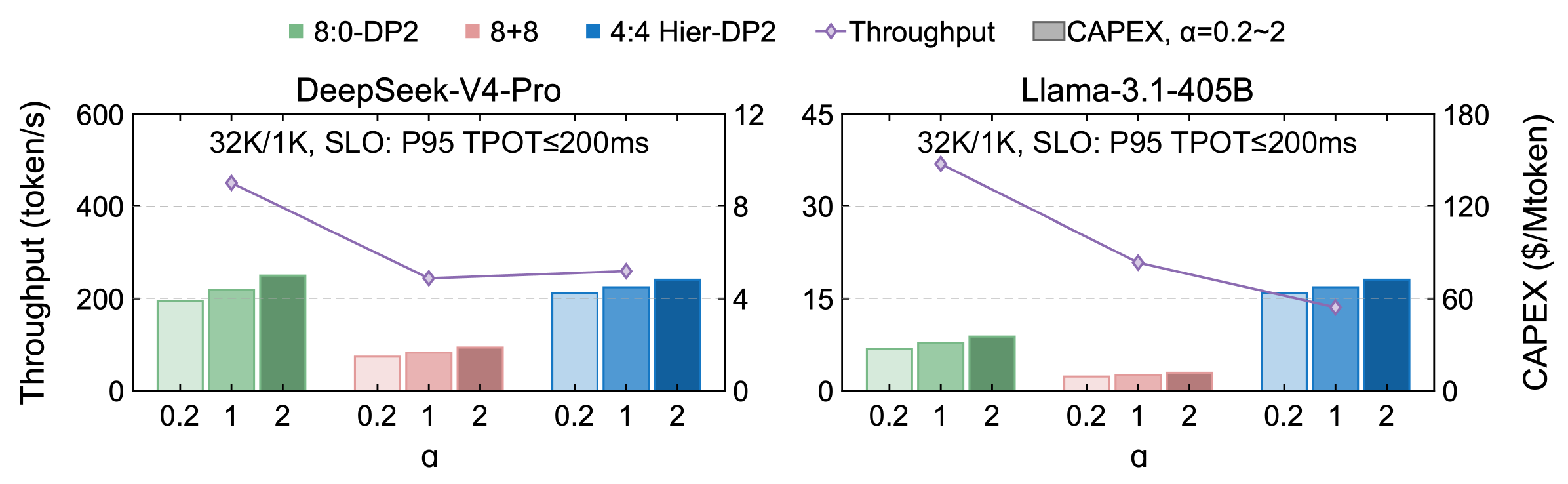}
    \caption{Comparison between full-HBF, peer and cascade designs using B200.}
    \label{hbf_arc2}
    \vspace{-0.2cm}
\end{figure}

\textbf{Which architecture is more cost-effective?} Fig.~\ref{hbf_arc2} compares full-HBF, peer (4:4, hier), and cascade architectures with equal stack counts using data parallelism (DP). Higher usable bandwidth gives full-HBF 1.74-2.72$\times$ and 1.77-1.85$\times$ the throughput of peer and cascade, respectively, owing to higher usable bandwidth. Peer with two replicas outperforms cascade on DeepSeek-V4 but underperforms on more bandwidth-demanding Llama-405B. However, cascade offers the lowest cost per token, averaging 22.7\% of full-HBF and 18.3\% of peer. This is attributed to its comparable throughput with fewer GPUs and better lifetime compared with full-HBF. 

\vspace{-0.15cm}
\subsection{Insights for HBF System Deployers~\label{hbf_sys}}
\begin{figure}[t]
    \centering
    \setlength{\abovecaptionskip}{-0.05cm}
    \includegraphics[width=\linewidth]{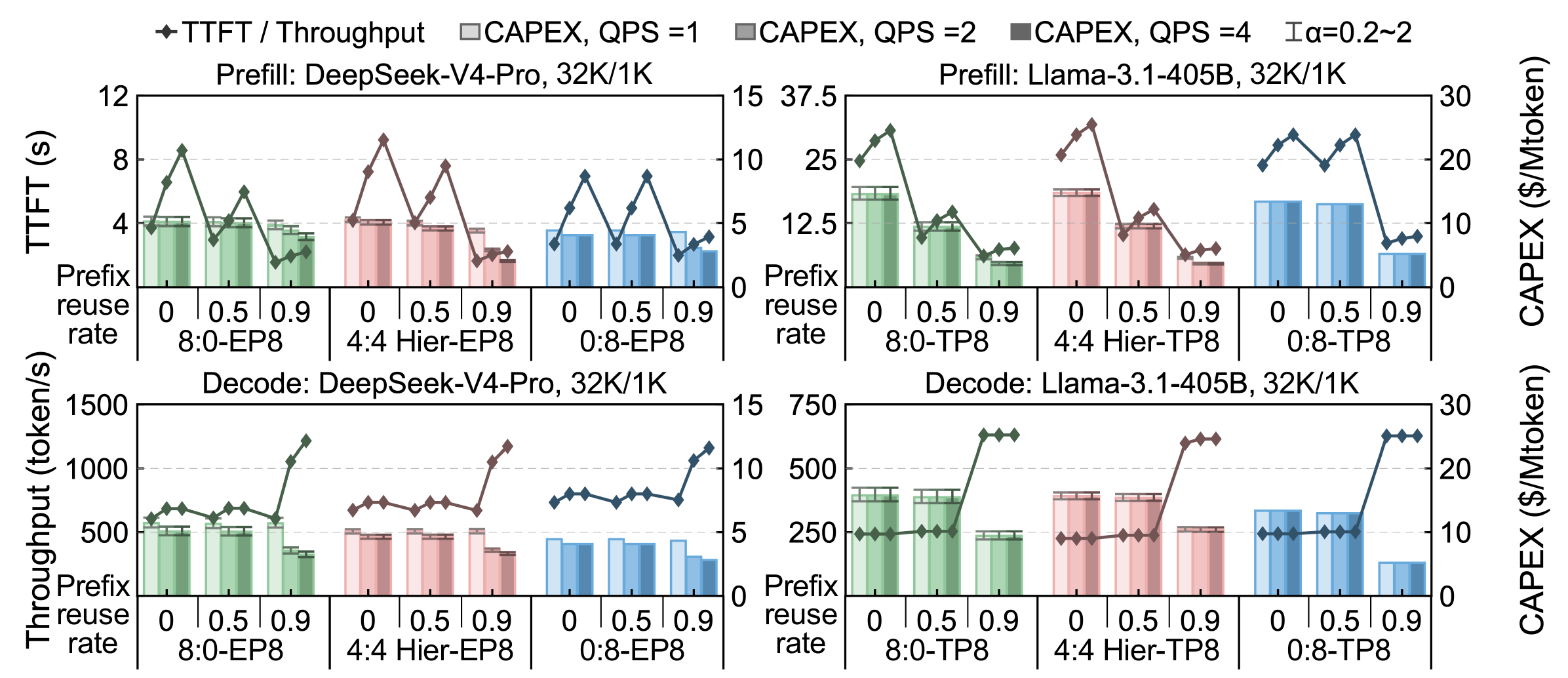}
    \caption{Evaluation of disaggregated P/D across prefix reuse rates using B200.}
    \label{hbf_sys1}
    \vspace{-0.5cm}
\end{figure}

\textbf{Should HBF serve prefill or decode?} Fig.~\ref{hbf_sys1} compares replacing HBM-based GPUs with HBF-augmented GPUs in either stage of disaggregated P/D under EP8. For prefill, higher prefix reuse exploits HBF's capacity to retain KV cache. At 0.9 reuse rate, full-HBF shows an average 48.5\% TTFT reduction and 4:4 hier offers average 39.5\% cost savings over HBM, with gains growing at higher QPS. For decode, the KV cache fits within or slightly exceeds HBM under the evaluated setup, so HBF hardly benefits from larger batches to improve throughput. HBM instead offers over 15.1\% lower cost per token and $<$50\% P95 TPOT. Overall, HBF deployment in prefill achieves 33.9\% reduced cost per token over decode.

\begin{figure}[t]
    \centering
    \setlength{\abovecaptionskip}{-0.05cm}
    \includegraphics[width=\linewidth]{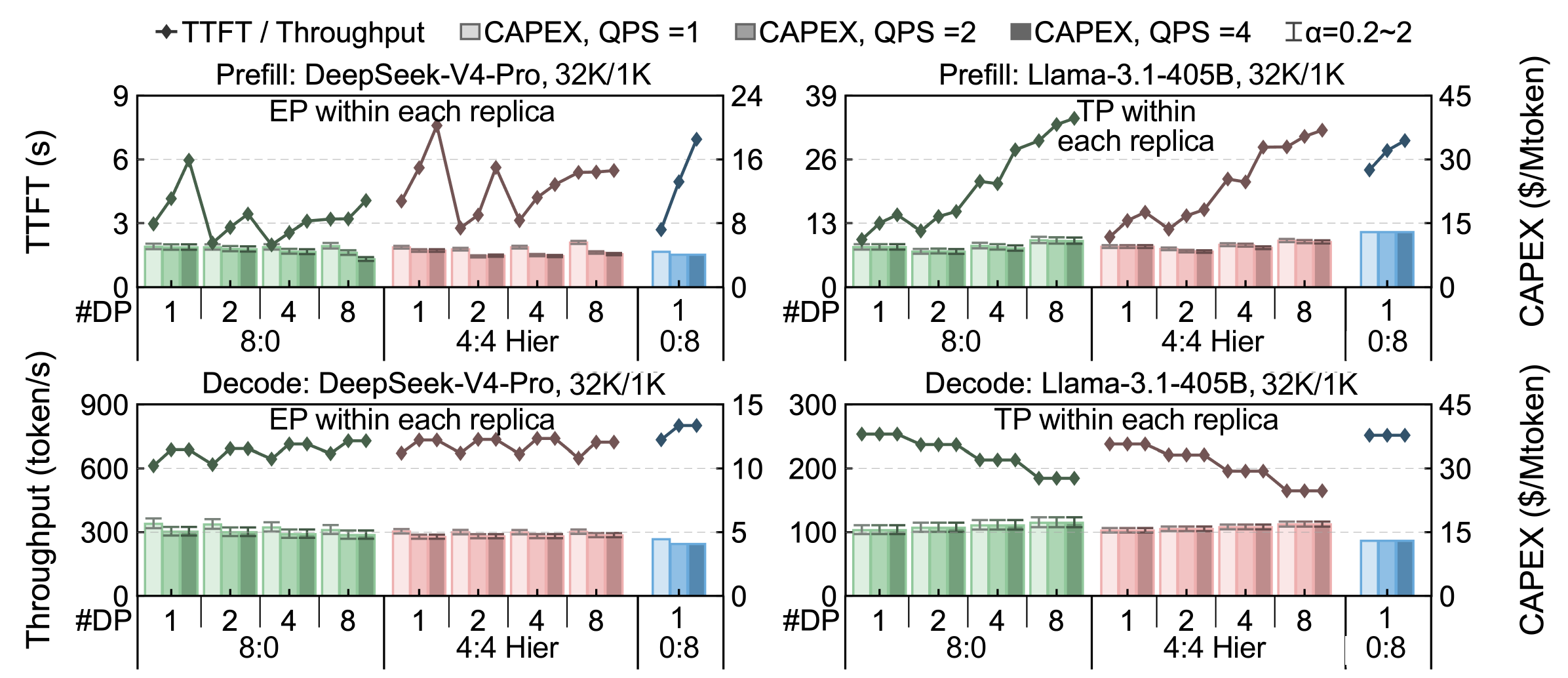}
    \caption{Evaluation of different HBF deployment replicas using B200.}
    \label{hbf_sys2}
    \vspace{-0cm}
\end{figure}

\textbf{Should HBF be deployed with more or fewer replicas?} Fig.~\ref{hbf_sys2} compares replica configurations. Prefill favors larger replicas for more persistent KV prefix caching, while decode preferences differ across models. For DeepSeek-V4, excessive EP introduces expert-balancing overhead. Full-HBF performs best with EP2-DP4 for prefill and DP8 for decode. For Llama-405B, TP incurs negligible overhead, but DP reduces weight-read amortization, making DP1 optimal for both stages.

\begin{figure}[t]
    \centering
    \setlength{\abovecaptionskip}{-0.05cm}
    \includegraphics[width=\linewidth]{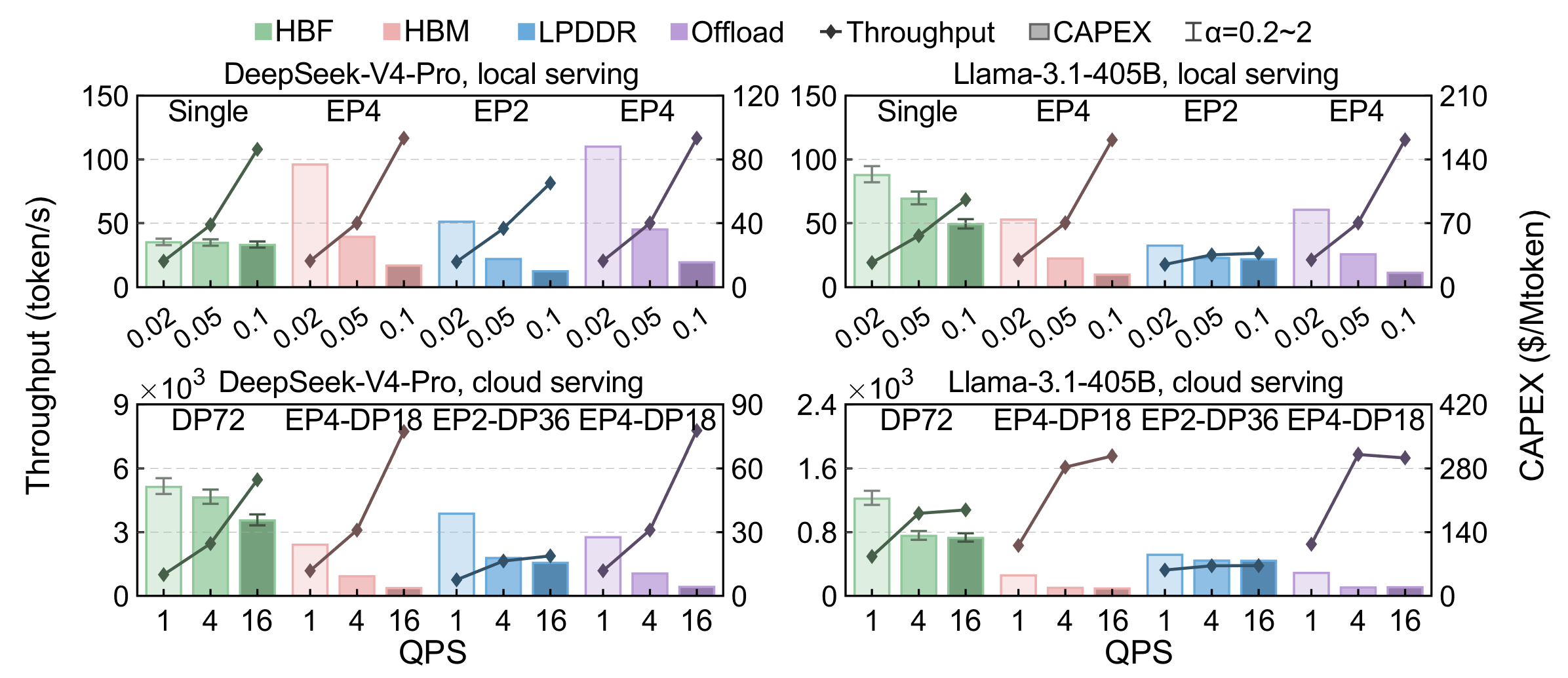}
    \caption{Comparison between capacity expansion approaches using Rubin.}
    \label{hbf_sys3}
    \vspace{-0.5cm}
\end{figure}

\textbf{Which capacity expansion approach is better?} Fig.~\ref{hbf_sys3} compares full-HBF Rubin with alternatives at 50\% prefix reuse in co-located serving with the minimal feasible replica, and disaggregated serving on a 72-GPU rack. Offloading targets KV data. Fewer GPUs enable HBF with up to 2.7$\times$, 1.4$\times$, and 3.1$\times$ cost reduction over HBM, LPDDR, and offloading on DeepSeek-V4, respectively, but the benefit vanishes at higher QPS. Llama-405B performs worse due to heavier writes. At rack scale, HBF delivers 2.9$\times$ LPDDR throughput but falls short of HBM and offloading, with no cost benefit. Higher prefix reuse may reduce HBF costs. Overall, HBF's cost advantage lies in supporting low-load services with fewer replicas, instead of expanding capacity at a fixed GPU count.

\subsection{Scopes and Limitations}
\textbf{Modeling:} We focus on GPUs and exclude emerging platforms such as 3D DRAM~\cite{li2025h2} and PiMs~\cite{gu2025pim}. The simulated execution graph differs from actual hardware execution. Perfect wear leveling is assumed and long-term performance degradation is not considered for HBF. The cost model omits maintenance costs and manufacturing costs such as yield. Autoregressive decoding without speculation is utilized.

\textbf{DSE:} We use co-located P/D to simplify HBF and architecture exploration. HBF parameter sweeps cover selected evaluation scenarios. Different sequence lengths and prefix reuse rates are examined, while real agentic traces remain for future work. Cost estimates use public data. We have open-sourced the framework\footnote{https://github.com/NICS-AIM/HBFCostSim} for self-defined reevaluation. 

\section{Summary}
We extend new insights to prior conclusions as follows:

\begin{itemize}
    \item Faster reads and higher parallelism are prioritized over interface bandwidth~\cite{li2026hbfsim}: Conditional. This holds for performance, but accelerated refresh offset cost savings, and could even increase costs when the HBF lifetime falls below the GPU service life. Therefore, maintenance-related parameters, such as read disturb tolerance and block size, deserve higher priority for cost-effectiveness.
    
    \item HBF wear-out can force premature GPU replacement~\cite{son2026exploring}: Incomplete. We reveal architecture-dependent cost penalties at identical HBF lifetime owing to residual values. Two mitigation paths are identified: raising P/E endurance to at least 3$\times$ for read-only workloads and 10$\times$ for broader serving workloads, or configuring GPUs to sustain high performance throughout the service life.
    
    \item HBF reduces prefill recomputation with KV reuse~\cite{wang2026flashaccel, yu2026characterizing}: Correct, but we further find that allocating HBF to prefill saves more cost per token over decode under P/D disaggregation. Extra capacity avoids computation in prefill, but struggles to convert into better weight-read amortization in decode without massive batches, especially as KV footprints shrink in newer models.
\end{itemize}

\section{Conclusion}
This paper presents HBFCostSim, a cross-layer framework for evaluating the cost-effectiveness of HBF-augmented LLM serving. The proposed cost model introduces service lifetime and residual value into analysis, and the framework integrates native vLLM scheduling with an efficient behavioral HBF model to capture scheduling-execution feedback and internal flash mechanisms. Based on HBFCostSim, the design space of HBF organization, architectures, and deployments are explored, providing key insights for cost-effective HBF designs.

\clearpage
\bibliographystyle{IEEEtran}
\bibliography{ref}{}

\end{document}